\documentclass[11pt,a4paper]{article}
\usepackage[margin=24mm]{geometry}
\usepackage{amsmath,amssymb,amsthm,mathtools}
\usepackage[hidelinks]{hyperref}
\usepackage{todonotes} 
\allowdisplaybreaks
\newcommand{\wt}{\widetilde}
\newcommand{\wh}{\widehat}

\newcommand{\bvf}{\boldsymbol{\varphi}}
\newcommand{\bM}{\boldsymbol{M}} 
\newcommand{\bL}{\boldsymbol{L}} 
\newcommand{\bN}{\boldsymbol{N}}

\newtheorem{theorem}{Theorem} 
\newcommand{\cR}{\mathcal{R}} 
\usepackage{amssymb,amsmath,amsthm}
\usepackage{eucal}
\usepackage{eepic}
\usepackage{epsfig,epic,picinpar}
\usepackage{a4,tikz}
\usepackage{tikz}
\usepackage[all]{xy}
\usepackage{color}
\usepackage{accents}
\usepackage{cancel} 
\usepackage{texdraw}
\usepackage{todonotes} 
\usepackage[toc]{appendix}

\newcommand{\kp}{\kappa} 
\newcommand{\wb}{\overline} 

\def\m@th{\mathsurround=0pt}
\mathchardef\bracell="0365
\def\upbrall{$\m@th\bracell$}
\def\undertilde#1{\mathop{\vtop{\ialign{##\crcr
    $\hfil\displaystyle{#1}\hfil$\crcr
     \noalign
     {\kern1.5pt\nointerlineskip}
     \upbrall\crcr\noalign{\kern1pt
   }}}}\limits}
\mathchardef\hatcell="0362
\def\dobrall{$\m@th\hatcell$}
\def\underhat#1{\mathop{\vtop{\ialign{##\crcr
    $\hfil\displaystyle{#1}\hfil$\crcr
     \noalign
     {\kern1.5pt\nointerlineskip}
     \dobrall\crcr\noalign{\kern1pt
   }}}}\limits}
\usetikzlibrary{arrows,automata}
\usetikzlibrary{positioning}
\def\theequation{\arabic{section}.\arabic{equation}}

\title{Elliptic seed and soliton solutions of the discrete and continuous elliptic KdV systems}

\author{Frank Nijhoff$^\dagger$, Ying-ying Sun$^\ddagger$ and Da-jun Zhang$^\P$\\ 
{\it $\dagger$School of Mathematics, University of Leeds, Leeds, UK} \\
{\it $\ddagger$  School of Mathematics,  University of Shanghai for Science and Technology, } \\
{\it Shanghai 200093, P.R. China}  \\ 
{\it $\P$ Department of Mathematics, Shanghai University, Shanghai 200444, P.R. China}}

\date{}
\begin{document}
\maketitle
\vspace{-5mm}
\abstract{We present elliptic seed and soliton solutions for the continuous  and discrete elliptic KdV system, 
introduced in 2003. The latter is a coupled partial difference system on the quad lattice in terms of 
three fields $u,s,w$, which is integrable in the sense of multidimensional consistency, Lax pair, and  
multi-soliton solutions. However it is not in the ABS list of scalar multi-affine quad equations, 
as it essentially involves more than one component of the dependent variables. 
We also present the seed solutions for the corresponding continuous and semi-discrete
equations, and derive the associated one-soliton solutions. We discuss possible relations 
with the Q4 (Adler's) equation in the ABS list. }

\section{The discrete elliptic KdV system}
\setcounter{equation}{0} 

The discrete elliptic KdV system, which was introduced in \cite{NP2003}, is a coupled system for three 
dependent variables $u=u(n,m)$, $w=w(n,m)$ and $s=s(n,m)$, which reads:  
\begin{subequations}\label{discrete}
\begin{align}
(p+q+u-\wh{\wt u})(p-q+\wh u-\wt u)
 &=p^2-q^2+g(\wt s-\wh s)(\wh{\wt s}-s),\label{da}\\
\left[\left(p+u-\frac{\wt w}{\wt s}\right)\wt s-\left(q+u-\frac{\wh w}{\wh s}\right)\wh s\right]\wh{\wt s}
 &=\left[\left(p-\wh{\wt u}+\frac{\wh w}{\wh s}\right)\wh s-\left(q-\wh{\wt u}+\frac{\wt w}{\wt s}\right)\wt s\right]s,\label{db}\\
\left[\left(p-\wt u+\frac ws\right)s+\left(q+\wt u-\frac{\wh{\wt w}}{\wh{\wt s}}\right)\wh{\wt s}\right]\wh s
 &=\left[\left(p+\wh u-\frac{\wh{\wt w}}{\wh{\wt s}}\right)\wh{\wt s}+\left(q-\wh u+\frac ws\right)s\right]\wt s,\label{dc}\\
\left(p+u-\frac{\wt w}{\wt s}\right)\left(p-\wt u+\frac ws\right)
 &=p^2-\cR(s\wt s),\label{dd}\\
\left(q+u-\frac{\wh w}{\wh s}\right)\left(q-\wh u+\frac ws\right)
 &=q^2-\cR(s\wh s).\label{de}
\end{align}
\end{subequations}
Here for the function $u=u(n,m)$ we used the abbreviations:
\[ \wt{u}=u(n+1,m)\ , ~\wh{u}=u(n,m+1)\ , ~\wh{\wt{u}}=u(n+1,m+1)\ , \] 
and similarly for the $w=w(n,m)$ and $s=s(n,m)$ fields. In \eqref{discrete} the $p$ and $q$ are lattice 
parameters associated with the $n$- and $m$-directions respectively of the lattice, and the function $\cR$ is given by 
\begin{equation}\label{Rdef}
\cR(z)=z^{-1}+3e+gz=Z^2\ ,
\end{equation}
where $e$ and $g$ are moduli of an elliptic curve, which is the standard Weierstrass curve in disguise.
In fact, setting 
\begin{equation}\label{invariants}
g_2=12e^2-4g,\qquad g_3=4eg-8e^3,
\end{equation} 
we recover the standard Weierstrass curve with moduli $g_2$, $g_3$ in coordinates $(x,y)$ by 
identifying $x=e+1/z$, and $y=2Z/z$. The curve is nonsingular if $e,g\in\mathbb C$ satisfy $g\ne0$ 
and $9e^2\ne4g$. The system \eqref{discrete}, albeit being quadrilateral in that the equations all 
involve only four points around an elementary quad, it does not fall in the classification 
of \cite{ABS2003} since it is neither scalar nor affine multilinear. 

In \cite{NP2003,SZN2017} we presented, apart from Lax pairs and other integrability aspects, $N$-soliton 
solutions, which are elliptic in the sense that the soliton parameters of the solutions lie on 
the elliptic curve of the parameters. In fact, we can parametrise the parameters as follows: 
\begin{subequations}\label{pPqQparms}\begin{align} 
 & p=\zeta(\delta+\omega)-\zeta(\delta)-\zeta(\omega)\  , \quad q=\zeta(\varepsilon+\omega)-\zeta(\varepsilon)-\zeta(\omega)\  ,    \\ 
 & P=\wp(\delta)-e\ , \qquad\qquad\qquad\quad   Q=\wp(\varepsilon)-e\ ,
\end{align}\end{subequations}
which imply that they lie on the parameter curve: 
\begin{equation}\label{parmcurve} 
\Gamma: \quad p^2=P+3e+\frac{g}{P}\  , \quad q^2=Q+3e+\frac{g}{Q}\ . 
\end{equation}
However, there exist other elliptic solutions as well. Note that, if $g=0$, the  equation 
\eqref{da} decouples from the other equations in the system, and in fact reduces to the 
lattice potential KdV equation (H1 in the ABS list of \cite{ABS2003}). In that case elliptic 
seed and $N$-soliton solutions were constructed, \cite{NA2010}, alongside those for all other 
equations in the ABS list, (cf. also \cite{AN2010} for the case of Q4). Adler's equation (Q4), 
\cite{Adler1998}, 
requires special treatment, and involves a deformation of the original parameter curve in 
order to find nontrivial (i.e. `germinating') seed solutions, cf. also \cite{AHN2007}. 
We will also present the elliptic solutions for the continuous 
counterparts of the elliptic lattice KdV system.

\section{Elliptic seed solution for the discrete elliptic KdV  system}
\setcounter{equation}{0}

In order to present the elliptic solutions discussed above we need to introduce 
some `half-period' elliptic functions, associated with the half 
periods $\omega$, $\omega'$ and $\omega''=-\omega-\omega'$ of the Weierstrass class of 
functions. Choosing a specific half-period $\omega$ with $\wp(\omega)=e$, and 
putting $\eta=\zeta(\omega)$ (where $\zeta$ is the standard Weierstrass $\zeta$-function and 
$\wp$ the standard Weierstrass $\wp$-function with moduli $g_2$ and $g_3$), we define
\begin{equation}\label{Fdef}
W(z)=\frac{\sigma(z+\omega)}{\sigma(z)\sigma(\omega)}e^{-\eta z},\qquad
V(z)=\frac{W'(z)}{W(z)}=\tfrac{1}{2}\frac{\wp'(z)}{\wp(z)-e}\ , 
\end{equation}
in terms of the Weierstrass $\sigma$-function $\sigma(z|2\omega,2\omega')$. 
In Appendix A we exhibit some key properties for these functions, but the most important being 
\begin{equation}\label{curve}
W(z)^2=\wp(z)-e,\qquad W'(z)^2=W(z)^4+3eW(z)^2+g\ ,
\end{equation}
the latter relation showing that $(W,W')$ lie on a quartic curve. Hence, these functions are 
also directly related to the Jacobi class of elliptic functions. 

The definition in \eqref{Fdef}, with $W(z)\sim z^{-1}$ near zero, fixes the signs under shifts. In particular, $W$ is not to be evaluated by choosing a new square-root branch independently at each point.

Fixing a sign of the square root  $\sqrt{g}\in\mathbb C$, we have the relation 
\begin{equation}\label{WWeq} 
W(z)W(z+\omega)=-\frac{e^{\eta\omega}}{\sigma^2(\omega)}=:\sqrt{g}\ .  
\end{equation} 
In fact, $g$ itself can be evaluated as 
\begin{equation}\label{geq} 
g=(\wp(z)-e)(\wp(z+\omega)-e)=\tfrac{1}{2}\wp''(\omega)\ ,  
\end{equation} 
from which, as the middle term needs to be independent of $z$, by setting $z=\omega'$ (another half period), we also get 
$g=(e'-e)(e''-e)$, in which $e'=\wp(\omega')$ and $e''=\wp(\omega+\omega')$. 

We are now ready to formulate the main result. 
\begin{theorem}[Discrete seed solution]\label{propdis}
Let $a\ne0$ be a constant, and set $b=a^{-1}$, and choose `deformed uniformising parameters' $\delta_\ast,\varepsilon_\ast$ such that
\begin{equation}\label{steps}
p^2=3e+(a^2+b^2)W(\delta_\ast)^2+2W'(\delta_\ast),\qquad
q^2=3e+(a^2+b^2)W(\varepsilon_\ast)^2+2W'(\varepsilon_\ast).
\end{equation}
Define 
\begin{equation}\label{disphase}
\xi_\ast=\xi_0+n\delta_\ast+m\varepsilon_\ast,\qquad
\ell_\delta=p-a\zeta(\delta_\ast)+bW(\delta_\ast),\qquad
\ell_\varepsilon=q-a\zeta(\varepsilon_\ast)+bW(\varepsilon_\ast)\ .
\end{equation}
A seed solution of \eqref{discrete} is
\begin{equation}\label{disseed}
u=a\zeta(\xi_\ast)+n\ell_\delta+m\ell_\varepsilon+u_0,\qquad
s=\frac{W(\xi_\ast)}{\sqrt{g}},\qquad
w=s\bigl[u+aV(\xi_\ast)\bigr].
\end{equation}
Here $\xi_0,u_0$ are arbitrary constants.
\end{theorem}
%In particular \eqref{disseed} implies 
%\begin{equation}\label{delliptic}
%s^2=\frac{\wp(\xi)-e}{g},\qquad
%\frac ws-u=\frac{a\wp'(\xi)}{2(\wp(\xi)-e)}.
%\end{equation}

\begin{proof} For the verification, write
\begin{equation}\label{abbr}
W_\ast=W(\xi_\ast),\quad \wt{W}_\ast=W(\xi_\ast+\delta_\ast),\quad \wh{W}_\ast=W(\xi_\ast+\varepsilon_\ast),\quad
\wh{\wt{W}}_\ast=W(\xi_\ast+\delta_\ast+\varepsilon_\ast) , 
\end{equation} 
and set $D:=W(\delta_\ast)$, $E:=W(\varepsilon_\ast)$.
The following identities are proven in Appendix A: 
\begin{subequations}\begin{align}
& \wh{\wt{W}}_\ast=W_\ast\frac{E\,\wt{W}_\ast-D\,\wh{W}_\ast}{E\,\wh{W}_\ast-D\,\wt{W}_\ast},\label{madd}\\
& D^2(W_\ast^2+\wt{W}_\ast^2)+2W'(\delta_\ast)W_\ast\wt{W}_\ast=W_\ast^2\wt{W}_\ast^2+g 
 ,\label{biquad}
\end{align}\end{subequations} 
where the second identity also holds with $(\delta_\ast,D,\wt{W}_\ast)$ replaced by $(\varepsilon_\ast,E,\wh{W}_\ast)$.

We will now examine the various equations in \eqref{discrete}.  

\noindent
\textit{i) The two edge equations: } 
Using \eqref{Zadd} and \eqref{Zadd0} respectively, setting $\kappa_1=\xi_\ast$ and  $\kappa_2=\delta_\ast$, \eqref{disseed} gives
\begin{equation}\label{edgefactors}
p+u-\frac{\wt w}{\wt s}=D\left(a\frac{W_\ast}{\wt{W}_\ast}-b\right),\qquad
p-\wt u+\frac ws=D\left(a\frac{\wt{W}_\ast}{W_\ast}-b\right).
\end{equation}
Since $ab=1$, using \eqref{biquad}, their product is
\begin{align}
D^2\left[a^2+b^2-\left(\frac{W_\ast}{\wt{W}_\ast}+\frac{\wt{W}_\ast}{W_\ast}\right)\right]
 &= (a^2+b^2)D^2+2W'(\delta_\ast)-W_\ast\wt{W}_\ast -\frac{g}{W_\ast\wt{W}_\ast} \notag\\
 &=p^2-3e-W_\ast\wt{W}_\ast-\frac{g}{W_\ast\wt{W}_\ast}=p^2-\cR(s\wt s)\ , \label{D2rel} 
\end{align}
using the identification \eqref{steps}. This proves \eqref{dd}. The same calculation with $q,\varepsilon_\ast$ proves \eqref{de}.

\noindent 
\textit{ii) The two coupled equations: }
By \eqref{edgefactors} and its shifts, together with the expression for $s$ in \eqref{disseed}, 
the left side minus the right side of \eqref{db} yields 
\begin{equation}\label{dbres}
\frac bg\bigl[-(D\wt{W}_\ast-E\wh{W}_\ast)\wh{\wt{W}}_\ast+(D\wh{W}_\ast-E\wt{W}_\ast)W_\ast\bigr]
=0\ , 
\end{equation}
as a consequence of \eqref{madd}. The difference of both sides of \eqref{dc} yields 
\begin{equation}\label{dcres}
\frac bg\bigl[D(\wt{W}_\ast\wh{\wt{W}}_\ast-W_\ast\wh{W}_\ast)+E(W_\ast\wt{W}_\ast-
\wh{W}_\ast\wh{\wt{W}}_\ast)\bigr]=0\ ,
\end{equation}
which also vanishes by virtue of \eqref{madd}.

\noindent
\textit{iii) The equation for $u$: }
From \eqref{edgefactors} we find 
\begin{subequations}\label{ufactors}\begin{align}
p+q+u-\wh{\wt{u}}= a\frac{DW_\ast+E\wh{\wt{W}}_\ast}{\wt{W}_\ast}-b(D+E)\ , \label{ufa} \\ 
p-q+\wh{u}-\wt{u}= a\frac{D\wt{W}_\ast-E\wh{W}_\ast}{W_\ast}-b(D-E)\ . \label{ufb}
\end{align}\end{subequations}
Moreover, from \eqref{madd} we have 
%\begin{subequations}
\begin{align} 
\frac{DW_\ast+E\wh{\wt{W}}_\ast}{\wt{W}_\ast}\,\frac{D\wt{W}_\ast-E\wh{W}_\ast}{W_\ast}=D^2-E^2\ , \label{BCone} 
\end{align} 
and hence, with $ab=1$, and using 
\[ (D\wt{W}_\ast-E\wh{W}_\ast)\wh{\wt{W}}_\ast=(D\wh{W}_\ast-E\wt{W}_\ast)W_\ast\ , \] 
(which is a consequence of \eqref{madd}), we compute 
\begin{align*} 
& \quad \quad  (p+q+u-\wh{\wt{u}}) (p-q+\wh{u}-\wt{u}) \\ 
&=(a^2+b^2)(D^2-E^2) -(D+E)\frac{D\wt{W}_\ast-E\wh{W}_\ast}{W_\ast}
-(D-E) \frac{DW_\ast+E\wh{\wt{W}}_\ast}{\wt{W}_\ast}\       \\ 
& = D^2\left[a^2+b^2-\left(\frac{W_\ast}{\wt{W}_\ast}+\frac{\wt{W}_\ast}{W_\ast}\right)\right]-
E^2\left[a^2+b^2-\left(\frac{W_\ast}{\wh{W}_\ast}+\frac{\wh{W}_\ast}{W_\ast}\right)\right]  \\ 
&
\quad \quad +ED(\wh{W}_\ast-\wt{W}_\ast)\left(\frac{1}{W_\ast} -\frac{\wh{\wt{W}}_\ast}{\wh{W}_\ast\wt{W}_\ast}\right)\ . 
\end{align*} 
Using now the relation \eqref{D2rel} and its counterpart with $\delta_\ast$ replaced by 
$\varepsilon_\ast$ the right-hand side of the last relation can be written as 
\[ p^2-q^2+(\wh{W}_\ast-\wt{W}_\ast)\left[ ED\left(\frac{1}{W_\ast} -\frac{\wh{\wt{W}}_\ast}{\wh{W}_\ast\wt{W}_\ast}\right)+\left(W_\ast-\frac{g}{W_\ast\wh{W}_\ast\wt{W}_\ast}\right) \right]\ , \] 
where the expression between brackets can be shown to be equal to $W_\ast-\wh{\wt{W}}_\ast$, 
namely we have the identity 
\begin{equation}
ED(\wh{W}_\ast\wt{W}_\ast-W_\ast\wh{\wt{W}}_\ast)=g-W_\ast\wt{W}_\ast\wh{W}_\ast\wh{\wt{W}}_\ast\ ,  
\label{crazy} 
\end{equation}
which is proven in Appendix A. Thus, we find that 
\begin{align*}
%&(p+q+u-\wh{\wt u})(p-q+\wh u-\wt u)\\
&\quad \quad  (p+q+u-\wh{\wt u})(p-q+\wh u-\wt u)=p^2-q^2+(\wh{W}_\ast-\wt{W}_\ast)(W_\ast-\wh{\wt{W}}_\ast) \\
%&\quad=(a^2+b^2)(y^2-z^2)+2\bigl[F'(\delta)-F'(\varepsilon)\bigr]+(f_1-f_2)(f_{12}-f)\\
&\quad=p^2-q^2+g(\wt s-\wh s)(\wh{\wt s}-s)  
\end{align*} 
\iffalse 
whereas by substituting \eqref{Fadd} for 
\begin{align} 
B(z-y)-(y+z)C&=2\bigl[F'(\delta)-F'(\varepsilon)\bigr]+(f_1-f_2)(f_{12}-f).\label{BCtwo}
\end{align}
For the second, substitute \eqref{Fadd} for $f_1,f_2$ and use \eqref{madd}; the numerator reduces to zero using the three relations $F'(v)^2=F(v)^4+3eF(v)^2+g$ for $v=\xi,\delta,\varepsilon$. Multiplying \eqref{ufactors}, and using \eqref{BCone}--\eqref{BCtwo}, yields
\begin{align*}
&(p+q+u-\wh{\wt u})(p-q+\wh u-\wt u)=p^2-q^2+(\wh{W}_\ast-\wt{W}_\ast)(W_\ast-\wh{\wt{W}}_\ast) \\
%&\quad=(a^2+b^2)(y^2-z^2)+2\bigl[F'(\delta)-F'(\varepsilon)\bigr]+(f_1-f_2)(f_{12}-f)\\
&\quad=p^2-q^2+g(\wt s-\wh s)(\wh{\wt s}-s).
\end{align*}
\fi 
using the identification $W_\ast=\sqrt{g}\,s$. 
This proves \eqref{da}, completing the verification of all five discrete equations. 
\end{proof} 

\paragraph{Remark 1:} The construction behind Theorem 1 of the seed solution hinges on the fact that if we simply 
set $u=\zeta(\xi) +nP+mQ$, for some identification of $P$ and $Q$ with $p$ and $q$ respectively, we get an 
elliptic solution of H1, cf. \cite{NA2010}, but we would not 
retrieve the $s$ terms in \eqref{da}. It is the addition of the $W$ term in \eqref{disphase} that 
allows the $s$-terms in \eqref{da} to appear. Hence there must be a nonzero coefficient $b$, whereas the computation 
in part \textit{i)} of the proof then asserts that $ab=1$.  Subsequently this computation yields the expressions 
\eqref{steps} for the lattice parameters. 

\paragraph{Remark 2:} The field $u$ in \eqref{disseed} is a potential containing $\zeta$ and affine terms. Thus ``Weierstrass-type'' does not mean that all three fields are doubly periodic on the original period lattice of the parameters. The seed solution for the 
quantities $s^2$ and $u-w/s:=U$, which are given by 
\begin{equation}\label{delliptic}
s^2=\frac{\wp(\xi_\ast)-e}{g},\qquad
u-\frac ws=-\frac{a}{2}\frac{\wp'(\xi_\ast)}{\wp(\xi_\ast)-e}\ , 
\end{equation}
are elliptic functions of their phase (uniformising variable). Note that in \cite{NZZ2025} a multi-quartic  
coupled system of quad equations was derived in terms of the variables $s$ and $U$ alone. 

\paragraph{Remark 3:} 
For prescribed $p,q$, the discrete shift steps must be obtained from \eqref{steps}. Alternatively, one may choose the steps first and define $p,q$ by those equations. Either square-root sign for $p$ or $q$ is allowed, provided the same value is used in \eqref{disphase}.
Note that the parameter $a$ is shared by all lattice directions in this seed family. For any finite set of directions indexed by $j$, choose $\delta_j,p_j$ satisfying
\[p_j^2=3e+(a^2+a^{-2})W(\delta_j)^2+2W'(\delta_j),\qquad
\ell_j=p_j-a\zeta(\delta_j)+a^{-1}W(\delta_j).\]
Then $\xi=\xi_0+\sum_j n_j\delta_j$ and
$u=a\zeta(\xi)+\sum_j n_j\ell_j+u_0$, $s=W(\xi)/\sqrt{g}$,
$w=s[u+aV(\xi)]$ restrict to Theorem~\ref{propdis} on every pair of directions. This establishes a common seed solution on each lattice face. 

\section{Semi-discrete seed solutions} 
\setcounter{equation}{0}

There are two types of continuum limits that we can consider, the so-called straight and 
skew continuum limits, \cite{HJN2016}. We will derive the elliptic seed 
solutions for both cases.

\subsection{Semi-discrete elliptic KdV from a straight continuum limit}

Keep $n$ fixed and let $q\to\infty$ with $x=m/q$ fixed. For $a\ne b$
choose the branch of \eqref{steps} on which $\varepsilon_\ast\to0$ and
$q\varepsilon_\ast\to a-b$. Near zero,
\[
 W(z)=\frac1z-\frac e2z+O(z^3),\qquad
 W'(z)=-\frac1{z^2}-\frac e2+O(z^2),\qquad
 \zeta(z)=\frac1z+O(z^3).
\]
Using $ab=1$, the second equation in \eqref{steps} gives
\[
 q^2=\frac{(a-b)^2}{\varepsilon_\ast^2}-e(a-b)^2+O(\varepsilon_\ast^2),\qquad
 q=\frac{a-b}{\varepsilon_\ast}-\frac{e(a-b)}2\varepsilon_\ast
       +O(\varepsilon_\ast^3).
\]
Substitution in $\ell_\varepsilon=q-a\zeta(\varepsilon_\ast)+bW(\varepsilon_\ast)$
then gives
\begin{equation}\label{semiexp}
 \varepsilon_\ast=\frac{a-b}{q}+O(q^{-3}),\qquad
 \ell_\varepsilon=-\frac{ae}{2}\varepsilon_\ast+O(\varepsilon_\ast^3)
                 =-\frac{ae(a-b)}{2q}+O(q^{-3}).
\end{equation}
Thus $m\varepsilon_\ast\to(a-b)x$ and $m\ell_\varepsilon\to-ae(a-b)x/2$.
The seed solution \eqref{disseed} becomes
\begin{equation}\label{semiseed}
\begin{aligned}
 \xi_\ast&=\xi_0+n\delta_\ast+(a-b)x,\qquad
 u=a\zeta(\xi_\ast)+n\ell_\delta-\tfrac12ae(a-b)x+u_0,\\
 s&=\frac{W(\xi_\ast)}{\sqrt{g}},\qquad
 w=s\bigl[u+aV(\xi_\ast)\bigr].
\end{aligned}
\end{equation}

In this limit, $\wt u=u(n+1,x)$ and $\wh u=u(n,x+1/q)$, so that
\[
 \wh u=u+\frac{u_x}{q}+O(q^{-2}),\qquad
 \wh{\wt u}=\wt u+\frac{(\wt u)_x}{q}+O(q^{-2}),
\]
and similarly for $s$ and $w$. Expanding \eqref{da}--\eqref{de} gives
the semi-discrete system
\begin{subequations}\label{straight:system}
\begin{align}
 (p+u-\wt u)^2+(u+\wt u)_x
     &=p^2+g(\wt s-s)^2,\label{semia}\\
 \left(p+u-\frac{\wt w}{\wt s}\right)\wt s^2
   -\left(p-\wt u+\frac ws\right)s^2
     &=(s\wt s)_x+\left(u+\wt u-\frac ws-\frac{\wt w}{\wt s}\right)s\wt s,
       \label{semib}\\
 \left(p+u-\frac{\wt w}{\wt s}\right)\left(p-\wt u+\frac ws\right)
     &=p^2-\cR(s\wt s),\label{semic}\\
 \left(u+\frac ws\right)_x+\left(u-\frac ws\right)^2
     &=\cR(s^2).\label{semid}
\end{align}
\end{subequations}
This system agrees with the one in \cite{SZN2017}; see also \cite{NZZ2025}. The seed
\eqref{semiseed} satisfies \eqref{straight:system}. The relations
\eqref{semib} and \eqref{semic} follow from \eqref{db}--\eqref{dd};
we check \eqref{semia} and \eqref{semid} explicitly. To verify the
constraint \eqref{semid}, we can use \eqref{curve} and
$V'=2W^2+3e-V^2$. With $W=W(\xi_\ast)$ and $V=V(\xi_\ast)$, we obtain
\begin{align}
 u_x&=-a(a-b)(W^2+3e/2),\qquad \frac ws-u=aV,\notag\\
 \left(u+\frac ws\right)_x+\left(u-\frac ws\right)^2
   &=2u_x+a(a-b)V'+a^2V^2
     =V^2=W^2+3e+\frac{g}{W^2}=\cR(s^2).
     \label{semiconstraint}
\end{align}
For \eqref{semia}, put $D=W(\delta_\ast)$,
$W_\ast=W(\xi_\ast)$ and
$\wt W_\ast=W(\xi_\ast+\delta_\ast)$. The addition formulas
\eqref{Fadd} and \eqref{Zadd0} give
\[
 p+u-\wt u=\frac aD\bigl[W_\ast\wt W_\ast-W'(\delta_\ast)\bigr]-bD.
\]
By \eqref{steps} and \eqref{curve}, the left-hand side of
\eqref{semia} minus its right-hand side is
\[
 \frac{a^2}{D^2}\bigl[W_\ast^2\wt W_\ast^2+g
      -D^2(W_\ast^2+\wt W_\ast^2)
      -2W'(\delta_\ast)W_\ast\wt W_\ast\bigr]=0,
\]
where the last equality follows from \eqref{biquad}.

\subsection{Semi-discrete elliptic KdV from a skew continuum limit}
Put $\Delta=q-p$. As $\Delta\to0$, keep $N=n+m$ and $\tau=m\Delta$ fixed.
Choose $\delta_\ast$ as a function of $p$ on a regular branch of
\eqref{steps}, and take $\varepsilon_\ast$ on the same branch at
$q=p+\Delta$. Then
\[
\varepsilon_\ast=\delta_\ast+\Delta\,\partial_p\delta_\ast+O(\Delta^2),
 \qquad
\ell_\varepsilon=\ell_\delta+\Delta\,\partial_p\ell_\delta+O(\Delta^2).
\]
Differentiation of \eqref{steps} and \eqref{disphase}, using
$W''=2W^3+3eW$, gives
\begin{equation}\label{sk:rates}
\begin{aligned}
 \partial_p\delta_\ast&=
 \frac{p}{W(\delta_\ast)\bigl[(a^2+b^2)W'(\delta_\ast)+2W(\delta_\ast)^2+3e\bigr]},\\
\partial_p\ell_\delta&=1+\bigl[a\wp(\delta_\ast)+bW'(\delta_\ast)\bigr]\,                                      \partial_p\delta_\ast .
\end{aligned}
\end{equation}
Since $n=N-m$,
\begin{equation}\label{sk:phase}
\begin{aligned}
 n\delta_\ast+m\varepsilon_\ast
     &=N\delta_\ast+m(\varepsilon_\ast-\delta_\ast)
       \longrightarrow N\delta_\ast+\tau\,\partial_p\delta_\ast,\\
 n\ell_\delta+m\ell_\varepsilon
     &=N\ell_\delta+m(\ell_\varepsilon-\ell_\delta)
       \longrightarrow N\ell_\delta+\tau\,\partial_p\ell_\delta.
\end{aligned}
\end{equation}
Thus the seed \eqref{disseed} becomes
\begin{equation}\label{sk:seed}
\begin{aligned}
\xi_\ast&=\xi_0+N\delta_\ast+\tau\,\partial_p\delta_\ast,\qquad
u=a\zeta(\xi_\ast)+N\ell_\delta+\tau\,\partial_p\ell_\delta+u_0,\\
 s&=\frac{W(\xi_\ast)}{\sqrt{g}},\qquad w=s\bigl[u+aV(\xi_\ast)\bigr].
\end{aligned}
\end{equation}

The $n$-shift sends $(N,\tau)$ to $(N+1,\tau)$, while the $m$-shift
sends it to $(N+1,\tau+\Delta)$. We write
\[
 \wt u=u(N+1,\tau),\qquad \undertilde{u}=u(N-1,\tau),\qquad
 \wh u=u(N+1,\tau+\Delta)=\wt u+\Delta(\wt u)_\tau+O(\Delta^2).
\]
We use the same convention for $s$ and $w$. Expanding \eqref{da}
at $N-1$, the two factors on its left have leading terms
$2p+\undertilde u-\wt u$ and $\Delta(u_\tau-1)$, while its right-hand
side is
$-2p\Delta-g\Delta(\wt s-\undertilde{s})s_\tau+O(\Delta^2)$.
The coefficient of $\Delta$ gives \eqref{sk:u}. The coefficients of
$\Delta$ in \eqref{db} and \eqref{dc} give \eqref{sk:sw} and
\eqref{sk:su}, respectively. The resulting system is
\begin{subequations}\label{sk:system}
\begin{align}
 (2p+\undertilde{u}-\wt u)(1-u_\tau)-g(\wt s-\undertilde{s})s_\tau
     &=2p,\label{sk:u}\\
 \bigl[(p+\undertilde{u})\wt s+(p-\wt u)\undertilde{s}\bigr]s_\tau
     &=(\wt s-\undertilde{s})(w_\tau-s),\label{sk:sw}\\
 \bigl[(p+u)\wt s+(p-u)\undertilde{s}+\undertilde{w}-\wt w\bigr]s_\tau
     &=(\wt s-\undertilde{s})s(u_\tau-1),\label{sk:su}\\
 \left(p+u-\frac{\wt w}{\wt s}\right)
       \left(p-\wt u+\frac ws\right)
     &=p^2-\cR(s\wt s),\label{sk:edge}\\
 \left(p-u+\frac{\undertilde{w}}{\undertilde{s}}\right)
     \left[1-\left(\frac ws\right)_\tau\right]
 +\left(p+\undertilde{u}-\frac ws\right)(1-u_\tau)
     &=2p-\undertilde{s}\,\cR'(s\undertilde{s})s_\tau.
       \label{sk:edgeflow}
\end{align}
\end{subequations}
The equation \eqref{sk:edge} is the $p$-edge \eqref{dd}.
To obtain \eqref{sk:edgeflow}, evaluate the two edge equations
\eqref{dd} and \eqref{de} at $N-1$, subtract the former from the latter,
divide by $\Delta$ and let $\Delta\to0$. This gives all five equations
in \eqref{sk:system}.

For the seed \eqref{sk:seed}, the first equation can be checked
directly. With $D=W(\delta_\ast)$ and $W_\ast=W(\xi_\ast)$,
\eqref{sk:rates} gives
\[
 1-u_\tau=
 \bigl[a(W_\ast^2-D^2)-bW'(\delta_\ast)\bigr]\partial_p\delta_\ast,
 \qquad
 \sqrt{g}\,s_\tau=W'(\xi_\ast)\partial_p\delta_\ast.
\]
The addition formula \eqref{Fadd} gives
\[
 2p+\undertilde u-\wt u
 =2D\left(\frac{aW'(\delta_\ast)}{W_\ast^2-D^2}-b\right),
 \qquad
 \wt W_\ast-\undertilde{W_\ast}
 =-\frac{2DW'(\xi_\ast)}{W_\ast^2-D^2}.
\]
Using \eqref{curve}, the left-hand side of \eqref{sk:u} reduces to
\[
 2D\bigl[(a^2+b^2)W'(\delta_\ast)+2D^2+3e\bigr]
       \partial_p\delta_\ast=2p,
\]
as required. The remaining equations follow by taking the same skew limit in the corresponding discrete relations verified in Theorem 1.

\section{The continuous elliptic KdV system}
\setcounter{equation}{0} 

The continuous system associated with \eqref{discrete}, given in \cite{NP2003,SZN2017}, reads   
\begin{eqnarray}
s_t &=& \frac{1}{4} s_{xxx} + \frac{3}{2} s_x\left[ \mathcal{R}(s^2)
-U^2-U\frac{s_x}{s}-\frac{1}{2}\frac{s_{xx}}{s}\right]\ ,  \\
U_t &=& \frac{1}{4} U_{xxx} - \frac{3}{2}U^2 U_x+\frac{3}{2}U_x \mathcal{R}(s^2)
-\frac{3}{4}\frac{s_x}{s} \left( \mathcal{R}(s^2)\right)_x\ , 
\end{eqnarray} 
for the functions $U(x,t)=u-w/s$~, and $s(x,t)$ obtained in the full continuum limit on both 
discrete variables. 

The equations for $u,s,w$ are given by 
\begin{subequations}\label{continuous}
\begin{align}
u_t&=u_{xxx}+6u_x^2-6gs_x^2,\label{ca}\\
s_t&=s_{xxx}+6u_xs_x-6gh_x\,s_x,\label{cb}\\
w_t&=w_{xxx}+3s_x(u_x+u^2-gs^2)_x-6gh_xw_x,\label{cc}\\
\left(u+\frac ws\right)_x+\left(u-\frac ws\right)^2
   &=\cR(s^2)\ , \label{constraint}
\end{align}
\end{subequations}
where the auxiliary derivative $h_x$ of a function $h$ is determined by
\begin{equation}\label{BQ}
 gh_x=\frac{s_{xx}+2us_x-2w_x}{2s}\ .  
 \end{equation}
 (The quantity $h$ is a variable analogous to $u$, in a dual system to \eqref{discrete}, cf. \cite{NP2003,NZZ2025}, 
 which we do not need to consider here, except for the above formula.)

The continuous analogue of Theorem~\ref{propdis} is as follows.
\begin{theorem}[Continuous seed]\label{propcon}
Let $ab=1$ and $a\ne b$. Define
\begin{equation}\label{conphase}
\xi=\xi_0+(a-b)x-6e(a-b)^3t,\qquad
\Omega=\frac{(a-b)^2(a^2+2)}{2}(9e^2-4g).
\end{equation}
Then a seed solution of \eqref{continuous} is
\begin{equation}\label{conseed}
u=a\left[\zeta(\xi)-\frac e2\xi\right]+\Omega t+u_0,\qquad
s=\frac{W(\xi)}{\sqrt{g}},\qquad
w=s\bigl[u+aV(\xi)\bigr].
\end{equation}
Equivalently, $\sqrt{g}\,w=W(\xi)u+aW'(\xi)$.
\end{theorem}

\begin{proof}
Write $W=W(\xi)$ and $V=V(\xi)$. From
\eqref{curve} and \eqref{conphase} we have
\begin{equation}\label{conident}
 W''=2W^3+3eW,\quad W'''=(6W^2+3e)W',\quad
 \xi_x=a-b,\quad \xi_t=-6e(a-b)^3.
\end{equation}
Differentiating \eqref{conseed} gives
\begin{align}
 u_x&=-a(a-b)(W^2+3e/2),&
 u_t&=-a\xi_t(W^2+3e/2)+\Omega,\label{derivatives1}\\
 \sqrt{g}\,s_x&=(a-b)W',&
 \sqrt{g}\,w_x&=(a-b)\bigl[W'u+aW(W^2+3e/2)\bigr].\label{derivatives2}
\end{align}
In particular, \eqref{BQ} gives
\begin{equation}\label{Bvalue}
 gh_x=-b(a-b)(W^2+3e/2).
\end{equation}

\noindent\textit{i) The spatial constraint.}
The calculation in \eqref{semiconstraint} applies with $\xi$ in place
of $\xi_\ast$, since $\xi_x=a-b$ and $w/s-u=aV(\xi)$. This gives
\eqref{constraint}.

\noindent\textit{ii) The equations for $u$ and $s$.}
Using \eqref{curve}, \eqref{conident} and $a(a-b)=a^2-1$, we obtain
\begin{align*}
 u_{xxx}+6u_x^2-6gs_x^2
   &=-2a(a-b)^3\bigl[(W')^2+WW''\bigr]
      +6a^2(a-b)^2(W^2+3e/2)^2-6(a-b)^2(W')^2\\
   &=-a\xi_t(W^2+3e/2)+\Omega=u_t.
\end{align*}
For the second equation, \eqref{derivatives1} and \eqref{Bvalue} give
\begin{align*}
 \sqrt{g}\,[s_{xxx}+6(u_x-gh_x)s_x]
  &=(a-b)^3\bigl[W'''-6(W^2+3e/2)W'\bigr]\\
  &=-6e(a-b)^3 W'=\sqrt{g}\,s_t .
\end{align*}

\noindent\textit{iii) The equation for $w$.}
Write $\sqrt{g}\,w=Wu+aW'$. Expand the third derivative of this product
and substitute \eqref{ca}, \eqref{cb} and \eqref{derivatives1}--\eqref{Bvalue}.
After collecting the terms in $W'$ and $W''$ we obtain
\begin{align*}
 &\sqrt{g}\,[w_{xxx}+3s_x(u_x+u^2-gs^2)_x-6gh_xw_x]
       -u\sqrt{g}\,s_t-Wu_t\\
 &\qquad =a(a-b)^3\bigl[W''''-6(W^2+3e/2)W''-12W(W')^2\bigr]\\
 &\qquad =a(a-b)^3\bigl[W'''-6(W^2+3e/2)W'\bigr]'=a\xi_tW''.
\end{align*}
Differentiating $Wu+aW'$ with respect to $t$ now gives \eqref{cc}.
\end{proof}

\paragraph{Remark:}
The continuous seed follows from \eqref{disseed} by taking the continuous limit as follows. 
Let us take the branch for which $p\delta_\ast\to a-b$ as
$\delta_\ast\to0$.
The expansions of the half-period function and the zeta function are
\begin{equation}\label{series}
 W(z)=\frac1z-\frac e2z+\frac{7e^2-4g}{40}z^3+O(z^5),\qquad
 \zeta(z)=\frac1z-\frac{g_2}{60}z^3+O(z^5).
\end{equation}
Inverting \eqref{steps} and substituting in \eqref{disphase} gives
\begin{equation}\label{dexp}
 \delta_\ast=\frac{a-b}{p}-\frac{e(a-b)^3}{2p^3}+O(p^{-5}),\qquad
 \ell_\delta=-\frac{ae(a-b)}{2p}
       +\frac{\Omega+3ae^2(a-b)^3}{12p^3}+O(p^{-5}).
\end{equation}
The same expressions hold for $q,\varepsilon_\ast,\ell_\varepsilon$.
Introduce the first two odd Miwa variables
\begin{equation}\label{Miwa}
 x=\frac np+\frac mq,\qquad
 t=\frac{n}{12p^3}+\frac{m}{12q^3}.
\end{equation}
We take $p,q\to\infty$ with $x,t$ tending to finite values and $|n/p^5|+|m/q^5|\to0$. Substituting \eqref{dexp} into \eqref{disphase} gives
\begin{equation}\label{confromdis}
\begin{aligned}
 \xi&=\xi_0+(a-b)x-6e(a-b)^3t,\\
 u&=a\zeta(\xi)-\frac{ae(a-b)}2x
 +\bigl[\Omega+3ae^2(a-b)^3\bigr]t+u_0.
\end{aligned}
\end{equation}
After absorbing the constant $ae\xi_0/2$ into $u_0$, this is
\eqref{conseed}.

For comparison, under the skew scaling of Section~3,
$n=N-m$, $q=p+\Delta$ and $\tau=m\Delta$, the variables in
\eqref{Miwa} have the limits
\[
 x\longrightarrow \frac{N}{p}-\frac{\tau}{p^2},\qquad
 t\longrightarrow \frac{N}{12p^3}-\frac{\tau}{4p^4}.
\]

\section{Elliptic one-soliton solution of the lattice system}\label{sec:onesoliton}
\setcounter{equation}{0}
%\begingroup
%\renewcommand{\theHequation}{sol.\arabic{equation}}

We now use the seed solution to generate elliptic soliton solutions to the 
elliptic KdV system. In fact, the soliton solutions that were derived in 
\cite{NP2003} from an elliptic Cauchy matrix scheme, are already elliptic in the sense that they 
contain soliton parameters that are on the elliptic curve $\Gamma$ of \eqref{parmcurve}.  
However, here we want to derive new elliptic solitons that arise from B\"acklund transformations 
on the elliptic seed solution, and that are elliptic in a different sense than the ones 
obtained previously. We note that, in the spirit of multidimensionally consistent quad systems, the B\"acklund 
transformations are just lattice shifts in additional directions of a multidimensional lattice 
in which the original system is embedded.

Introduce a third lattice direction with parameter $r$ and denote its shift by a bar.
For any of the lattice shifts $T_i$ associated with its lattice parameter $p_i$, 
such as in the original lattice $(p_i,T_i)=(p,\wt{\phantom u}),(q,\wh{\phantom u})$, we 
impose \eqref{discrete} on each $\{p_i,r\}$-face (i.e., replace $q$ by $r$ and the 
$\wh{\phantom{a}}$ shift by a $\overline{\phantom{a}}$ shift). 
Consistency around the cube
\cite{NP2003,NZZ2025} gives an auto-B\"acklund transformation
$(u,s,w)\mapsto(\wb u,\wb s,\wb w)$. The two side faces determine the
transformed fields, which satisfy \eqref{discrete} on the upper $(p,q)$-face.
In particular, the common $r$-edge of the consistency cube obeys
\begin{equation}\label{sol:edge}
 \left(r+u-\frac{\wb w}{\wb s}\right)
 \left(r-\wb u+\frac ws\right)=r^2-\cR(s\wb s).
\end{equation}

Consider now the Lax representation of the system \eqref{discrete}, cf. \cite{NP2003,SZN2017,NZZ2025}, namely 
\begin{subequations} \begin{equation}\label{eq:zerocurv} 
\wt{\bvf}=\bL(K)\bvf\  , \quad  \wh{\bvf}=\bM(K)\bvf\quad \Rightarrow\quad \wh{\bL} \bM=\wt{\bM} \bL
\end{equation} 
with matrices $\bL(K)$ and $\bM(K)$, depending on a spectral 
parameter $K$ (associated with a companion spectral parameter $k$, s.t. 
$(k,K)$ lies on the parameter curve \eqref{parmcurve}), given by:
\begin{equation}\label{eq:LaxL} 
\bL(K)=\left( \begin{array}{cc}
p-\wt{u}+\frac{g}{K}\wt{s}w & 1-\frac{g}{K}\wt{s}s \\
\begin{array}{l} K+3e-p^2+g\wt{s}s \\
+(p-\wt{u})(p+u)+\frac{g}{K}\wt{w}w \end{array} & p+u-\frac{g}{K}\wt{w}s
\end{array}\right)
\end{equation}
and $\bM(K)$ given in a similar form with $p$ replaced by $q$ and $\wt{\phantom{a}}$ 
replaced by $\wh{\phantom{a}}$. Let us supplement this Lax pair by another 
copy of the shift relation, with $p$ replaced by $r$ and $\wt{\phantom{a}}$ 
by $\wb{\phantom{a}}$: 
\begin{equation} \label{Darb} \wb{\bvf}=\bN(K)\bvf=
\left( \begin{array}{cc}
r-\wb{u}+\frac{g}{K}\wb{s}w & 1-\frac{g}{K}\wb{s}s \\
\begin{array}{l} K+3e-r^2+g\wb{s}s \\
+(r-\wb{u})(r+u)+\frac{g}{K}\wb{w}w \end{array} & r+u-\frac{g}{K}\wb{w}s
\end{array}\right)\bvf\  . 
\end{equation} \end{subequations}  
Now, the compatibility on the side faces of the compatibility cube gives
$\wt{\bN}\bL=\overline{\bL}\bN$, and $\wh{\bN}\bM=\wb{\bM}\bN$. We can consider 
\eqref{Darb} as a Darboux transformation acting on solutions of the lattice system. 

Using \eqref{sol:edge} the determinant $\det(\bN)=r^2-k^2$, provided $(k,K)$ lies on the 
parameter curve $\Gamma$, which can be factorised as 
\[ \det(\bN(K))=r^2-k^2=R+\frac{g}{R}-K-\frac{g}{K}=\frac{1}{R}(R-K)\left(R-\frac{g}{K}\right)\ ,  \]
where we assume $R$ to be the associated coordinate to $r$ on the parameter curve, i.e. 
$r^2=R+3e+g/R$. Thus, there are two values of the spectral parameter $K$ for which $\bN$ has 
a zero eigenvalue, namely $K=R=:K_1$ and $K=g/R=:K_2$, in which case the matrix is of rank 1. 

Setting $\bvf=(\varphi_1,\varphi_2)^T$ to be the eigenvectors of $\bN(K)$, which correspond to the fixed points of the Darboux map \eqref{Darb}, we consider now the ratio $H:=\varphi_2/\varphi_1$ at these two singular 
points, namely for the matrices $\bN(R)$ and $\bN(g/R)$. Thus we get 
\[ H_1=\frac{\varphi_2}{\varphi_1}(K_1)\  , \quad {\rm and}\quad H_2=\frac{\varphi_2}{\varphi_1}(K_2)\  , \] 
the evaluations of these ratios at the two singular points of the spectral parameter, in which case 
we have 
\begin{equation}\label{G} 
H_i=-\frac{r-\wb{u}+\frac{g}{K_i}\wb{s}w}{1-\frac{g}{K_i}s\wb{s}}\   \quad 
\Rightarrow\quad \wb{u}= r+H_i+G_i\wb{s}\ , \quad {\rm with} \quad  G_i:=\frac{g}{K_i}(w-sH_i)\ , 
\end{equation} 
from using the first row of the matrix equation \eqref{Darb}. This gives us two relations 
between $\wb{u}$ and $\wb{s}$, (namely for $i=1,2$), in terms of the given variables 
$u,s,w$, from which these new solutions can be computed. The second row of \eqref{Darb}, 
which holds simultaneously by virtue of the eigenvalue being zero, yields a relation for 
$\wb{w}$ in terms of the original values. Thus, we find the following expressions for the 
new solutions in terms of the original values: 
\begin{equation}\label{seedrels} 
\wb{s} = \frac{H_2-H_1}{G_1-G_2}\  , \quad \wb{u}=r+H_2+G_2\wb{s} \ , \quad 
\wb{w}= \frac{R}{G_2}+\left( r+u-\frac{gs}{G_2}\right)\wb{s}\ .
\end{equation} 
It remains to determine the $H_i$, for which we need to consider the Lax relations for the eigenfunctions.  
%\todo[inline]{Question: What determines $H$ as an expression in terms of the original values only?} 

To do this, we apply the above formulas to the seed solution \eqref{disseed}. Consider the spectral parameter value
$K_\ast=a^2W^2(\kappa_\ast)=a^2(\wp(\kappa_\ast)-e)$
with the corresponding value
$k_\ast=a\wp'(\kp_\ast)/(2(\wp(\kp_\ast)-e))$. 
For this value of the spectral parameter in the Lax matrix $L(K_\ast)$, evaluated for the seed solution, 
adopts the form (obviously $\bM(K_\ast)$, evaluated for the seed, has a similar form): 
\begin{equation}\label{seedLax} 
L(K_\ast)=\left(\begin{array}{cc} D\left(a(\wt{W}_\ast/W_\ast)-b\right)-\frac{w}{s}\left(1-\frac{1}{K_\ast}W_\ast\wt{W}_\ast\right) & 1-\frac{1}{K_\ast}W_\ast\wt{W}_\ast \\ 
 L_{21}(K_\ast) & D\left( a(W_\ast/\wt{W}_\ast)-b\right)+\frac{\wt{w}}{\wt{s}}\left(1-\frac{1}{K_\ast}W_\ast\wt{W}_\ast \right)\end{array}\right) 
\end{equation}
 Here $L_{21}(K_\ast)$ is the lower-left entry of \eqref{eq:LaxL} evaluated on the seed. By \eqref{dd},
\[
 \det L(K_\ast)=p^2-K_\ast-3e-g/K_\ast .
\]

We now construct a common solution of  scalar-normalised 
Lax equations $\wt{\bvf}=L\bvf$ and $\wh{\bvf}={\bM}\bvf$, for  
the eigenfunction of $\bN(K)$ for a generic value $K=K_\gamma=a^2W(\gamma)^2$ of the spectral parameter.  
The corresponding eigenfunction takes the form $\bvf_\gamma=P_\gamma(1,H_\gamma)^{\mathsf T}$, where we set 
\begin{align}
 H_\gamma=u+a[\zeta(\xi_\ast+\gamma)-\zeta(\xi_\ast)-\zeta(\gamma)]\quad \Rightarrow \quad 
  G_\gamma&=b\sqrt{g}\,\frac{W(\xi_\ast+\gamma)}{W(\gamma)},\label{sol:HG} 
\end{align} 
the latter following from \eqref{G}. Then by substitution using the addition identities
\eqref{Fadd} and \eqref{Zadd0}, and the seed edge factors \eqref{edgefactors}, we can compute 
\begin{align*}
\frac{\wt{P}_\gamma}{P_\gamma}&= D\left(a\frac{\wt{W}_\ast}{W_\ast}-b\right)-  
\left[u+aV(\xi_\ast)-H_\gamma\right]\left(1-\frac{1}{K_\gamma}W_\ast \wt{W}_\ast\right) \\ 
&= a\left(D\frac{\wt{W}_\ast}{W_\ast}-\frac{W(\gamma)W(\xi_\ast+\gamma)}{W(\xi_\ast)}\right) 
-b\left( D-\frac{W(\xi_\ast+\gamma)\,W(\xi_\ast+\delta_\ast)}{W(\gamma)} \right) \\ 
&= \frac{\sigma(\gamma-\delta_\ast)\,\sigma(\xi_\ast)\,\sigma(\xi_\ast+\delta_\ast+\gamma)}{\sigma(\gamma)\,\sigma(\delta_\ast)\,\sigma(\xi_\ast+\gamma)\,\sigma(\xi_\ast+\delta_\ast)}
\left(a -b \frac{W(\gamma-\delta_\ast)}{W(\gamma)}\right)\  , 
\end{align*}
and similarly for $\wh{P}_\gamma/P_\gamma$. The same identities give $L_{21}+L_{22}H_\gamma
=\wt H_\gamma\bigl(L_{11}+L_{12}H_\gamma\bigr),$
which verifies the second row. The $q$-direction follows similarly. 
Solving simultaneously the corresponding homogeneous linear 
difference equations we are led to the plane-wave factors 
\begin{align} 
 P_\gamma&=\frac{\sigma(\xi_\ast+\gamma)}{\sigma(\xi_\ast)}
             C_{\delta_\ast}(\gamma)^n C_{\varepsilon_\ast}(\gamma)^m\ , \quad {\rm with}\quad 
 & C_{\delta_\ast}(\gamma)&=\frac{\sigma(\gamma-\delta_\ast)}{\sigma(\gamma)\sigma(\delta_\ast)}
               \left(a-b\frac{W(\gamma-\delta_\ast)}{W(\gamma)}\right)\ .\label{sol:wave}
\end{align}
These plane-wave factors are the main ingredients in the soliton solution. 

Turning now to the computation of the elliptic 1-soliton solution from the formulae 
\eqref{seedrels}, we choose the two values of $\gamma$, namely $\gamma=\alpha$ with $K=R=a^2W(\alpha)^2$ and 
$\gamma=\beta$ such that
$W(\beta)=-\sqrt{g}/[a^2W(\alpha)]$. Then $K_\beta=g/R=a^2W^2(\beta)$, $R$ being the B\"acklund parameter discussed earlier. 
At these values of $K$, and in order to get a nontrivial result, we consider 
a linear combination of the form $\bvf_\alpha+c_0\bvf_{-\alpha}$ (see Remark 1 below), and at 
$g/R$ we take $\bvf_\beta$.
The first formula in \eqref{seedrels} gives the relative weight, i.e. a factor 
of the form  
\begin{equation}\label{sol:rho}
 \rho=c_0\frac{P_{-\alpha}}{P_\alpha}
      \frac{G_{-\alpha}-G_\beta}{G_\alpha-G_\beta}
 =\rho_0\frac{\sigma(\xi_-)}{\sigma(\xi_+)}
 \left(\frac{C_{\delta_\ast}(-\alpha)}
            {C_{\delta_\ast}(\alpha)}\right)^n
 \left(\frac{C_{\varepsilon_\ast}(-\alpha)}
            {C_{\varepsilon_\ast}(\alpha)}\right)^m \ , 
\end{equation}
where $\xi_\pm=\xi_\ast+\beta+\omega\pm\alpha$, which enters an interpolation formula for the 
corresponding discrete Riccati solution (see e.g. \cite{AN2010} for the scalar case).  
The half-period identity
$W(\xi_\ast)W(\xi_\ast+\omega)=\sqrt{g}$ and the sigma addition
formula allow one to absorb a constant factor into $\rho_0$. For the two pure
branches put
\begin{equation}\label{sol:branches}
 u_\pm=n\ell_\delta+m\ell_\varepsilon+u_0+r
       +a[\zeta(\xi_\pm)-\zeta(\beta)-\eta\mp\zeta(\alpha)].
\end{equation}
They have
\[
 s_\pm=\pm\frac{W(\xi_\pm)}{\sqrt{g}},\qquad
 w_\pm=s_\pm[u_\pm+aV(\xi_\pm)].
\]
With $H_2=H_\beta$ fixed, both $\bar u$ and $\bar w$ in
\eqref{seedrels} are affine in $\bar s$. Hence the same $\rho$
gives all three one-soliton fields:
\begin{subequations}\label{sol:fields}
\begin{align}
 u^{[1]}&=\frac{u_++\rho\,u_-}{1+\rho},\label{sol:u}\\*
 s^{[1]}&=\frac{W(\xi_+)-\rho\,W(\xi_-)}
                  {\sqrt{g}(1+\rho)},\label{sol:s}\\*
 w^{[1]}&=\frac{W(\xi_+)[u_++aV(\xi_+)]-\rho\,W(\xi_-)[u_-+aV(\xi_-)]}
                  {\sqrt{g}(1+\rho)}.\label{sol:w}
\end{align}
\end{subequations}
The limits $\rho_0=0$ and $\rho_0\to\infty$ give the two translated
elliptic backgrounds. The formulas hold for distinct $R,g/R$ and
generic parameters. Note that the `interpolating' form of these solutions 
of the coupled Riccati equations, which is the form of the BT in this 
multicomponent case, is similar to the ones for the Riccati solutions appearing in the 
scalar case, cf. \cite{AN2010}.
%\endgroup

From \eqref{seedrels} we find
\[
 \left(r+u-\frac{\wb w}{\wb s}\right)
 \left(r-\wb u+\frac ws\right)
 =\left(gs-\frac{R}{\wb s}\right)
  \left(\frac{1}{Rs}-\wb s\right)
 =r^2-\cR(s\wb s),
\]
as required by \eqref{sol:edge}. The Lax relations on the two side
faces give the shifts of the kernel ratios $H_1,H_2$, which in turn
determine the transformed fields through \eqref{seedrels}. Hence, by
consistency around the cube, the fields in \eqref{sol:fields} satisfy
\eqref{discrete} on the upper face.

\paragraph{Remark 1:} At $K=R$, the parameters $\alpha$ and $-\alpha$ generically give two linearly independent eigenfunctions of the seed Lax pair. Choosing either one gives a translated elliptic background. Their linear combination $\bvf_\alpha+c_0\bvf_{-\alpha}$ introduces the relative weight $\rho$ in \eqref{sol:rho} and yields the one-soliton solution \eqref{sol:fields}.

\paragraph{Remark 2:} 
We note here that the introduction of the spectral parameter value 
$K_\ast=a^2W^2(\kappa_\ast)=a^2(\wp(\kappa_\ast)-e)$, when $a^2 \neq 1$ amounts to a deformation of the parameter 
curve, somewhat in the spirit of \cite{AHN2007,AN2010}.  
In fact, this value of the spectral parameter is no longer a coordinate of the original parameter curve $\Gamma$, if 
$a^2\neq 1$, but $\kp_\ast$ rather uniformises a deformed curve 
\[ \Gamma_\ast:\quad k_\ast^2=K_\ast+3e_\ast+\frac{g_\ast}{K_\ast}\ , \quad {\rm with} \quad 
e_\ast=a^2e\ , ~ g_\ast=a^4 g \  , \] 
where $k_\ast=a\wp'(\kp_\ast)/(2(\wp(\kp_\ast)-e))$. 

\paragraph{Remark 3:} 
We now consider the limit $g\to0$, in which the parameter
curve degenerates to that of the lattice potential KdV equation.
Take $b=a^{-1}$, $\xi_0=\omega$ and
$\beta=\omega+\beta_0$, where
$W(\beta_0)=-a^2W(\alpha)$.

Put $c^2=3e$. From \eqref{curve}, we have
\[
 W(z)\longrightarrow\frac{c}{\sinh(cz)},\qquad
 \zeta(z)\longrightarrow c\coth(cz)-ez,\qquad
 \zeta(\omega+z)-\eta\longrightarrow-ez,
\]
and
\[
 \sigma(z)\longrightarrow
 e^{-ez^2/2}\frac{\sinh(cz)}{c}.
\]
The expressions are understood by continuity when $e=0$.

Define
\[
 p_0=c\frac{a\cosh(c\delta_\ast)-b}
              {\sinh(c\delta_\ast)},\qquad
 q_0=c\frac{a\cosh(c\varepsilon_\ast)-b}
              {\sinh(c\varepsilon_\ast)},\qquad
 \kappa=ac\coth(c\alpha).
\]
Then \eqref{disphase} gives
\[
 \ell_\delta\longrightarrow p-p_0+ae\delta_\ast,
 \qquad
 \ell_\varepsilon\longrightarrow q-q_0+ae\varepsilon_\ast.
\]
Substituting these limits into \eqref{sol:branches}, and
absorbing the constant term into $u_0$, we obtain
\[
 u_\pm\longrightarrow
 u_0+n(p-p_0)+m(q-q_0)+r\mp\kappa.
\]

Similarly, using the above limits in \eqref{sol:rho},
the exponential factors cancel, and we obtain
\[
 \rho\longrightarrow
 \rho_0
 \left(\frac{p_0+\kappa}{p_0-\kappa}\right)^n
 \left(\frac{q_0+\kappa}{q_0-\kappa}\right)^m.
\]
Consequently, \eqref{sol:u} becomes
\[
 u^{[1]}\longrightarrow
 u_0+n(p-p_0)+m(q-q_0)+r-\kappa
 +\frac{2\kappa\rho}{1+\rho}.
\]

Furthermore, \eqref{steps} and the curve relation
$r^2=R+3e+g/R$ yield
\[
 p_0^2-p^2=q_0^2-q^2=\kappa^2-r^2
 =3e(a^2-1).
\]
Thus we recover a one-soliton solution of the lattice
potential KdV equation on an affine background.

For a constant background, take $p=p_0$, $q=q_0$
and $r=\kappa$. For $e\ne0$, this is achieved by
$a=b=1$, while for $e=0$ the same choice of signs
is possible with $a^2\ne1$ and nonzero lattice parameters.
The solution then reduces to
\[
 u^{[1]}\longrightarrow
 u_0+\frac{2r\rho}{1+\rho},\qquad
 \rho=\rho_0
 \left(\frac{p+r}{p-r}\right)^n
 \left(\frac{q+r}{q-r}\right)^m.
\]
Under the Miwa scaling \eqref{Miwa}, the constant-background solution has
\[
 \rho=\rho_0e^{2rx+8r^3t},\qquad
 u=u_0+\frac{2r\rho}{1+\rho},\qquad u_x=\frac{4r^2\rho}{(1+\rho)^2}.
\]
Here $u$ solves the potential KdV equation and $v=u_x$ solves $v_t=v_{xxx}+12vv_x$ in the normalisation of \eqref{ca}.

\section{Semi-discrete and continuous one-soliton solutions}
\setcounter{equation}{0}

The one-soliton fields are still given by \eqref{sol:fields}.
In the following we obtain the corresponding semi-discrete and continuous solutions
by taking the limits in \eqref{sol:rho} and \eqref{sol:branches}.

\subsection{Straight continuum limit}

Let $q\to\infty$ with $x=m/q$ fixed and $n$ fixed, as in
Section~3.1. By \eqref{semiexp}, the phase and the two branches become
\begin{equation}\label{sol:straight:phase}
\begin{aligned}
 \xi&=\xi_0+n\delta_\ast+(a-b)x,\qquad
 z_\pm=\xi+\beta+\omega\pm\alpha,\\
 u_\pm&=n\ell_\delta+u_0-\frac{ae(a-b)}2x+r
       +a[\zeta(z_\pm)-\zeta(\beta)-\eta\mp\zeta(\alpha)].
\end{aligned}
\end{equation}
As $\varepsilon_\ast\to0$, the plane-wave factor in
\eqref{sol:rho} has the expansion
\[
 \log\frac{C_{\varepsilon_\ast}(-\alpha)}{C_{\varepsilon_\ast}(\alpha)}
=2\varepsilon_\ast\left[\zeta(\alpha)-\frac{b}{a-b}V(\alpha)\right]+O(\varepsilon_\ast^3).
\]
Since $m\varepsilon_\ast\to(a-b)x$, we obtain
\begin{equation}\label{sol:straight:rho}
 \rho=\rho_0\frac{\sigma(z_-)}{\sigma(z_+)}
 \left(\frac{C_{\delta_\ast}(-\alpha)}
            {C_{\delta_\ast}(\alpha)}\right)^n
 \exp\left\{2[(a-b)\zeta(\alpha)-bV(\alpha)]x\right\}.
\end{equation}
Substitution of \eqref{sol:straight:phase} and
\eqref{sol:straight:rho} into \eqref{sol:fields} gives the
one-soliton solution of the straight semi-discrete system
\eqref{straight:system}.

\subsection{Skew continuum limit}

For the skew limit, put $N=n+m$ and keep $\tau=m(q-p)$ fixed as
$q-p\to0$. Using \eqref{sk:phase}, we have
\begin{equation}\label{sol:skew:phase}
\begin{aligned}
 \xi&=\xi_0+N\delta_\ast+\tau\,\partial_p\delta_\ast,\qquad
 z_\pm=\xi+\beta+\omega\pm\alpha,\\
 u_\pm&=N\ell_\delta+\tau\,\partial_p\ell_\delta+u_0+r
       +a[\zeta(z_\pm)-\zeta(\beta)-\eta\mp\zeta(\alpha)].
\end{aligned}
\end{equation}
The corresponding limit of \eqref{sol:rho} is
\begin{equation}\label{sol:skew:rho}
 \rho=\rho_0\frac{\sigma(z_-)}{\sigma(z_+)}
 \left(\frac{C_{\delta_\ast}(-\alpha)}
            {C_{\delta_\ast}(\alpha)}\right)^N
 \exp\left\{\tau\,\partial_p
 \log\frac{C_{\delta_\ast}(-\alpha)}
               {C_{\delta_\ast}(\alpha)}\right\},
\end{equation}
where the $p$-derivative acts through $\delta_\ast(p)$, with
$\alpha$ fixed. Thus \eqref{sol:fields}, together with
\eqref{sol:skew:phase} and \eqref{sol:skew:rho}, gives the
one-soliton solution of the skew semi-discrete system
\eqref{sk:system}.

\subsection{Full continuous limit}

The continuous limit of the one-soliton solution gives a
one-soliton solution of the continuous elliptic KdV system
\eqref{continuous}, which consists of three coupled evolution
equations for the fields $u,s,w$, together with the spatial
constraint. The auxiliary quantity $h_x$ is determined by
\eqref{BQ}. We now derive this solution by taking the
continuous limit described in the Remark following
Theorem~\ref{propcon}. The phase and the two branches are
\begin{equation}\label{sol:continuous:phase}
\begin{aligned}
 \xi&=\xi_0+(a-b)x-6e(a-b)^3t,\qquad
 z_\pm=\xi+\beta+\omega\pm\alpha,\\
 u_\pm&=u_0+r-\frac{ae(a-b)}2x
       +[\Omega+3ae^2(a-b)^3]t +a[\zeta(z_\pm)-\zeta(\beta)-\eta\mp\zeta(\alpha)],
\end{aligned}
\end{equation}
where $\Omega$ is given in \eqref{conphase}. To take the same limit
in the plane-wave factor, use \eqref{dexp}. For
$d=\delta_\ast$ or $\varepsilon_\ast$, with $\alpha$ fixed, we have
\[
\begin{aligned}
 \log\frac{C_d(-\alpha)}{C_d(\alpha)}
 &=2d\left[\zeta(\alpha)-\frac{b}{a-b}V(\alpha)\right]\\
 &\quad-\frac{d^3V(\alpha)}{3}\left[
 2W(\alpha)^2+\frac{b[6W(\alpha)^2+3e]}{a-b}
 +\frac{3b^2[2W(\alpha)^2+3e]}{(a-b)^2}
 +\frac{2b^3V(\alpha)^2}{(a-b)^3}\right]+O(d^5).
\end{aligned}
\]
It follows that
\begin{equation}\label{sol:continuous:rho}
\begin{aligned}
 \rho={}&\rho_0\frac{\sigma(z_-)}{\sigma(z_+)}
 \exp\Bigl\{2[(a-b)\zeta(\alpha)-bV(\alpha)]x\\
 &-\Bigl(4V(\alpha)\bigl[2(a-b)(a^2+b^2+1)W(\alpha)^2
       +9b^2(a-b)e+2b^3V(\alpha)^2\bigr]+12e(a-b)^3\zeta(\alpha)\Bigr)t\Bigr\}.
\end{aligned}
\end{equation}
The continuous one-soliton solution of \eqref{continuous} is
then given by \eqref{sol:fields}, with $u_\pm$ and $\rho$ as in
\eqref{sol:continuous:phase} and \eqref{sol:continuous:rho}.

\section{Discussion} 

Currently there exist two elliptic versions of the lattice KdV equation, namely Adler's equation Q4, \cite{Adler1998}, 
which arose from the permutability condition of the B\"acklund transformations of the Krichever-Novikov equation, 
and the elliptic KdV system \eqref{discrete}, which came from a direct linearisation approach with an elliptic 
Cauchy kernel, \cite{NP2003}. These two distinct `ellipticisations' of KdV are quite different in nature: 
Q4 is a scalar affine-linear quad lattice equation with lattice parameters on an elliptic curve, 
for which relatively few results exist to date on explicit solutions, apart from the $N$-soliton solutions constructed in \cite{AN2010}. 
The underlying structure, e.g. in terms of a direct linearisation scheme, is still not fully understood, and 
they exhibit what could be called a \textit{bi-elliptic} aspect in that they involve a novel type of 
addition formulae involving two elliptic curves with distinct moduli.   

In contrast to Q4, the elliptic lattice KdV system \eqref{discrete} is a multi-component quad system of equations, 
where the lattice parameter curve is only visible through the edge equations which contain the function 
$\cR(z)$, of \eqref{Rdef}, of the elliptic curve $\Gamma$. Nonetheless, the $N$-soliton solutions contain 
solution parameters that lie on the elliptic curve, and are as such elliptic in that sense. However, they are 
different from the solutions considered here, which are in some sense bi-elliptic in the spirit of the 
corresponding solutions of Q4, in that their construction again involves a departure from the original 
parameter curve. These novel solutions  for the variables $U=u-w/s$ and $s$, which are the variables 
in which the system can be written as a 2-component multi-quartic quad system, cf. \cite{NZZ2025}, 
are truly elliptic functions, but they are no longer doubly periodic on the original period lattice, 
but on that of a deformed curve. 

We expect that the results on these elliptic 1-soliton solutions can be extended to the case of 
$N$ solitons, either by setting up an elliptic direct linearisation scheme (noting that the original 
direct linearisation scheme of \cite{NP2003,SZN2017} already employed an elliptic Cauchy kernel, so this would involve 
a kind of double ellipticisation), or by following the iterative Riccati scheme of \cite{AN2010}, 
taking into account that the system \eqref{discrete} would amount to solving at each stage a coupled 
system of discrete Riccati equations, rather than a scalar Riccati equation. We intend to pursue 
one or the other, or both, lines of further development in a future publication. We hope that these 
results will also produce new insights not only into the structure of the Q4 equation.

\section*{Acknowledgment}

This work was supported by the National Natural Science Foundation of China (Grant Nos. 12671301, 
1241540016, 12271334 and 12471235). FWN is grateful to the Mathematics Department of 
Shanghai University for its hospitality 
during which this project was done.

\section*{Appendix A: identities for half-period elliptic functions} 
\def\theequation{A.\arabic{equation}}
\setcounter{equation}{0}

Here we present some key identities for the half-period elliptic function $W(\kappa)$ defined in \eqref{Fdef}. 
A basic identity is the functional relation ($\forall \kp,\lambda$) 
\begin{align} \label{Wzeta} 
W(\kp)W(\lambda)& =W(\kp+\lambda)\left[\zeta(\kp)+\zeta(\lambda)+\zeta(\omega)-\zeta(\kp+\lambda+\omega)\right]  \\
&= -W(\kp-\lambda)\left[\zeta(\kp)-\zeta(\lambda)+\eta-\zeta(\kp-\lambda+\omega) \right]\ ,  
\end{align} 
where $\zeta(\kp)=\zeta(\kp|2\omega,2\omega')$ is the Weierstrass $\zeta$-function with the same periods $2\omega,2\omega'$. 
The identities needed in the proofs of the seed solution are
\begin{align}
W(\kp_1+\kp_2)&=\frac{W(\kp_1)W'(\kp_2)-W(\kp_2)W'(\kp_1)}{W(\kp_1)^2-W(\kp_2)^2} 
= -W(\kp_1)W(\kp_2)\frac{k_1-k_2}{K_1-K_2}\ ,\label{Fadd}
\end{align} 
and 
\begin{subequations} \begin{align} 
\zeta(\kp_1+\kp_2)-\zeta(\kp_1)-\zeta(\kp_2)
 &=V(\kp_1)-\frac{W(\kp_2)W(\kp_1+\kp_2)}{W(\kp_1)}\label{Zadd0} \\
 &=-V(\kp_1+\kp_2)-\frac{W(\kp_1)W(\kp_2)}{W(\kp_1+\kp_2)}\ , \label{Zadd}
\end{align}\end{subequations} 
with
\begin{align}
k_i=\zeta(\kp_i+\omega)-\zeta(\kp_i)-\eta\  , \quad K_i= W^2(\kp_i)=\wp(\kp_i)-e\  . 
\end{align}
They follow from the addition formula \eqref{Wzeta} as well as from the relation ($\forall \kp,\lambda,\mu$) 
%\begin{align*} 
%W(\kp)W(\lambda)& =W(\kp+\lambda)\left[\zeta(\kp)+\zeta(\lambda)+\zeta(\omega)-%\zeta(\kp+\lambda+\omega)\right]  \\
%&= -W(\kp-\lambda)\left[\zeta(\kp)-\zeta(\lambda)+\eta-\zeta(\kp-\lambda+\omega) \right]\ ,  
%\end{align*} 
\begin{align} 
\zeta(\kp)+\zeta(\lambda)+\zeta(\mu)-\zeta(\kp+\lambda+\mu)&= 
\frac{\sigma(\kp+\lambda)\,\sigma(\kp+\mu)\,\sigma(\lambda+\mu)}{\sigma(\kp)\,\sigma(\lambda)\,\sigma(\mu)\,\sigma(\kp+\lambda+\mu)} \notag \\ 
&= \frac{\wp(\lambda)-\wp(\kp)}{\zeta(\kp+\mu)-\zeta(\kp)-\zeta(\lambda+\mu)+\zeta(\lambda)}\ . \end{align} 
Applying this formula for $\mu=\omega$, and using the periodicity 
relations
\begin{equation}\label{period} 
W(-\kp)=-W(\kp)\ , \quad W(\kp+2\omega)=W(\kp)\ ,      
\end{equation}
we can derive formulae like 
%In general we can derive from the above formulae the relation 
\begin{align}\label{mkdv} 
%\zeta(\xi+\delta)+\zeta(\varepsilon)-\zeta(\xi+\varepsilon)-\zeta(\delta)&= 
\frac{W(\xi+\delta)W(\varepsilon)-W(\xi+\varepsilon)W(\delta)}{W(\xi+\delta+\epsilon)}
&=\zeta(\xi+\delta)+\zeta(\varepsilon)-\zeta(\xi+\varepsilon)-\zeta(\delta)\notag \\ 
&= \frac{W(-\delta)W(\xi+\delta)-W(-\varepsilon)W(\xi+\varepsilon)}{W(\xi)}\ , 
\end{align}
which yields in particular the relation \eqref{madd}. Note that, viewed as a discrete equation 
for a dependent variable $W$, the functional equation \eqref{mkdv} is identical to the lattice 
potential modified KdV equation, cf. e.g. \cite{NA2010}. 

Furthermore, the relation \eqref{biquad} can be derived in a slightly round-about 
way. In fact, using the standard relation 
\[ \frac{\sigma(\xi+\delta)\,\sigma(\xi-\delta)}{\sigma^2(\xi)\,\sigma^2(\delta)}=\wp(\delta)-\wp(\xi)\  , \] 
let us consider 
\begin{align*} 
& W(\delta)[W(\xi+\delta)+W(\xi-\delta)]=-W(-\delta)W(\xi+\delta)+W(\delta)W(\xi-\delta) \\ 
& = -W(\xi)\left[ \zeta(\xi+\delta)-\zeta(\delta)+\zeta(\omega)-\zeta(\xi+\omega)\right]
+ W(\xi)\left[ \zeta(\xi-\delta)+\zeta(\delta)+\zeta(\omega)-\zeta(\xi+\omega)\right] \\ 
& = W(\xi)\left[\zeta(\xi-\delta)-\zeta(\xi+\delta)+2\zeta(\delta) \right]= 
W(\xi) \frac{\sigma^2(\xi)\,\sigma(2\delta)}{\sigma(\xi-\delta)\,\sigma(\xi+\delta)\,\sigma^2(\delta)}\\ 
&=  \frac{(\sigma(2\delta)/\sigma^4(\delta))\,W(\xi)}{\wp(\delta)-\wp(\xi)}\  , 
\end{align*} 
which, with $\wt{W}=W(\xi+\delta)$, $\undertilde{W}=W(\xi-\delta)$, is a form of the McMillan map, namely 
\[ \wt{W}+\undertilde{W}=-\frac{aW}{b^2-W^2}\  , \quad {\rm with} \quad 
a=\frac{\wp'(\delta)}{W(\delta)}\ , \quad b^2=\wp(\delta)-e\  . \] 
This is essentially an addition formula for the Jacobi ${\rm sn}$ function. 
Here we used also the identity $\sigma(2\delta)/\sigma^4(\delta)=-\wp'(\delta)$. 

\iffalse 
\[ \wp(\xi)+\wp(\xi+\delta)+\wp(\delta)=\tfrac{1}{4}
\left(\frac{\wp'(\xi+\delta)+\wp'(\xi)}{\wp(\xi+\delta)-\wp(\xi)}\right)^2\  , \] 
$(W(\xi),W(\xi+\delta))$ 
obey the  relation: 
\[ W^2(\delta)[W^2(\xi)+W^2(\xi+\delta)]-W^2(\xi)W^2(\xi+\delta)=g+[4W^2(\delta)+6e+2V(\xi)V(\xi+\delta)]\frac{W^2(\xi)W^2(\xi+\delta)}{W^2(\xi)+W^2(\xi+\delta)}\ . \]
\fi 

As can be readily checked, this McMillan map has an invariant 
\[ I=(b^2-\wt{W}^2)(b^2-W^2)-a\wt{W} W\ .   \] 
Note that for $\delta$ in general position, the shifts $n\delta$ are distinct modulo
the period lattice of $W$. Thus the elliptic function $I(\xi)$,
which also has period $\delta$, is constant. Then we can evaluate $I$ at a specific value of $\xi$, for instance $\xi=\omega$, in which case 
we find $I=W^4(\delta)-g$. Thus, we find the biquadratic identity
\begin{equation}\label{truebiquAad} 
W^2(\xi)W^2(\xi+\delta)-W^2(\delta)\left(W^2(\xi)+W^2(\xi+\delta)\right)-\frac{\wp'(\delta)}{W(\delta)}W(\xi)W(\xi+\delta) +g=0\  .      
\end{equation} 
With $\wp'(\delta)=2W(\delta)W'(\delta)$ this leads to eq. \eqref{biquad}. 

We finish by proving the identity \eqref{crazy}. Using the relation \eqref{WWeq} and the fact that 
$W$ is an odd function of its argument, we compute on the one hand 
\begin{align*}
& W(\xi)W(\xi+\delta+\varepsilon)\left[W(\delta)W(\varepsilon)-W(\xi+\delta)W(\xi+\varepsilon)\right] \\ 
&\qquad = - W(\xi)W(\xi+\delta+\varepsilon)\left[W(\delta)W(-\varepsilon)-W(\xi+\delta)W(-\xi-\varepsilon)\right] \\ 
& \qquad = W(\xi)W(\xi+\delta+\varepsilon)W(\varepsilon-\delta)\left[\zeta(\delta)-\zeta(\varepsilon) -\zeta(\xi+\delta)+\zeta(\xi+\varepsilon) \right] \\ 
&\qquad =\frac{\sigma(\varepsilon-\delta)\,\sigma(\xi+\delta+\varepsilon)\,\sigma(\xi)}{\sigma(\delta)\,\sigma(\varepsilon)\,\sigma(\xi+\delta)\,\sigma(\xi+\varepsilon)}
\,\frac{\sigma(\xi+\omega)\,\sigma(\xi+\delta+\varepsilon+\omega)\,\sigma(\varepsilon-\delta+\omega)}{\sigma(\xi)\,\sigma(\xi+\delta+\varepsilon)\,\sigma(\varepsilon-\delta)\,\sigma^3(\omega)}\,e^{-2\eta(\xi+\varepsilon)}\ . 
\end{align*}
On the other hand, we have 
\begin{align*}
&W(\xi+\delta)W(\xi+\varepsilon)\left[ W(\delta)W(\varepsilon) -W(\xi+\delta+\omega)W(\xi+\varepsilon+\omega)\right]\\ 
& \qquad = -W(\xi+\delta)W(\xi+\varepsilon) \left[ W(\delta)W(-\varepsilon)- W(\xi+\delta+\omega)W(-\xi-\varepsilon-\omega) \right]  \\ 
& \qquad = W(\xi+\delta)W(\xi+\varepsilon) W(\varepsilon-\delta) \left[\zeta(\delta)-\zeta(\varepsilon)-\zeta(\xi+\delta+\omega)+\zeta(\xi+\varepsilon+\omega) \right] \\ 
&\qquad =\frac{\sigma(\varepsilon-\delta)\,\sigma(\xi+\delta+\varepsilon+\omega)\,\sigma(\xi+\omega)}{\sigma(\delta)\,\sigma(\varepsilon)\,\sigma(\xi+\delta+\omega)\,\sigma(\xi+\varepsilon+\omega) } \,
\frac{\sigma(\xi+\delta+\omega)\,\sigma(\xi+\epsilon+\omega)\,\sigma(\varepsilon-\delta+\omega)}{\sigma(\xi+\delta)\,\sigma(\xi+\varepsilon)\,\sigma(\varepsilon-\delta)\,\sigma^3(\omega)} e^{-2\eta(\xi+\varepsilon)}\ .  
\end{align*}
Both computations, after some cancellations of factors, produce the same result, namely:
\[ \cdots=\frac{\sigma(\xi+\delta+\varepsilon+\omega)\,\sigma(\xi+\omega)\,\sigma(\varepsilon-\delta+\omega)}{\sigma(\delta)\,\sigma(\varepsilon)\,\sigma(\xi+\delta)\,\sigma(\xi+\varepsilon)\,\sigma^3(\omega)}e^{-2\eta(\xi+\varepsilon)}\ .  \]


\begin{thebibliography}{9}
\bibitem{Adler1998}
V.E. Adler,
B\"acklund transformation for the Krichever--Novikov equation,
\emph{Int. Math. Res. Not.} \textbf{1} (1998), 1--4.

\bibitem{ABS2003}
V.E. Adler, A.I. Bobenko and Yu.B. Suris,
Classification of integrable equations on quad-graphs. The consistency approach,
\emph{Commun. Math. Phys.} \textbf{233} (2003), 513--543.

\bibitem{AHN2007}
J. Atkinson, J. Hietarinta and F.W. Nijhoff,
Seed and soliton solutions for Adler's lattice equation,
\emph{J. Phys. A: Math. Theor.} \textbf{40} (2007), F1--F8.

\bibitem{AN2010}
J. Atkinson and F.W. Nijhoff,
A constructive approach to the soliton solutions of integrable quadrilateral lattice equations,
\emph{Commun. Math. Phys.} \textbf{299} (2010), 283--304.

\bibitem{HJN2016}
J. Hietarinta, N. Joshi and F.W. Nijhoff,
\emph{Discrete Systems and Integrability},
Cambridge University Press, Cambridge, 2016.

%\bibitem{2022-LZ-JNS}
%X. Li and D.J. Zhang,
%Elliptic soliton solutions: $\tau$ functions, vertex operators and bilinear identities,
%\emph{J. Nonlinear Sci.} \textbf{32} (2022), 70.

\bibitem{NA2010}
F.W. Nijhoff and J. Atkinson,
Elliptic $N$-soliton solutions of ABS lattice equations,
\emph{Int. Math. Res. Not.} \textbf{2010} (20), 3837--3895.

\bibitem{NP2003}
F.W. Nijhoff and S.E. Puttock,
On a two-parameter extension of the lattice KdV system associated with an elliptic curve,
\emph{J. Nonlinear Math. Phys.} \textbf{10} (Suppl. 1) (2003), 107--123.

\bibitem{NZZ2025}
F.W. Nijhoff, C. Zhang and D.J. Zhang,
The elliptic lattice KdV system revisited,
\emph{Theor. Math. Phys.} \textbf{224} (2025), 1234--1256.

\bibitem{SZN2017}
Y.Y. Sun, D.J. Zhang and F.W. Nijhoff,
The Sylvester equation and the elliptic Korteweg--de Vries system,
\emph{J. Math. Phys.} \textbf{58} (2017), 033504.



\end{thebibliography}
\end{document}